\documentclass{article}
\usepackage{spconf}

\usepackage{amsmath,amssymb}
\usepackage{bm}
\usepackage{booktabs}
\usepackage{cite}
\usepackage{graphicx}
\usepackage{hyperref}
\usepackage{orcidlink}
\usepackage{makecell}
\usepackage[tracking=true]{microtype}
\usepackage{multirow}
\usepackage[table]{xcolor}
\usepackage{pgfplots}
\usepackage{pgfplotstable}
\usepackage{silence}
\usepackage{subcaption}
\usepackage{tikz}
\usepackage[normalem]{ulem}
\usepackage{xurl}

\pgfplotsset{compat=1.9}
\usepgfplotslibrary{fillbetween}
\usetikzlibrary{arrows,arrows.meta,backgrounds,calc,fit,positioning,shapes.geometric}

\SetTracking[context=tighttable,spacing={-50*,0*,50*}]{encoding=OT1}{-50}

\newcommand{\MC}[1]{\mathcal{#1}}
\newcommand{\MRM}[1]{\mathrm{#1}}
\newcommand{\TAG}[1]{{\mathrm{#1}}}
\NewDocumentCommand{\settf}{ O{} O{1} }{\{#2,...,#1\}}
\newcommand{\SUM}{\sum\limits}
\newcommand{\stz}{\rule{0mm}{2.3ex}}

\newcommand{\plotlinewidth}{1.5pt}
\pgfplotsset{
    every axis plot/.append style={
        line width=\plotlinewidth,
        mark options={solid},
    },
    every axis/.append style={
        tick label style={font=\normalsize},
        label style={font=\normalsize},
        grid=major,
        grid style={line width=.3pt, draw=gray!50},
        y tick label style={
            /pgf/number format/.cd,
            fixed,
            fixed zerofill,
            precision=1
        },
    },
}

\pgfplotstableread[col sep=comma, row sep=\\]{
    R,DMN_matched_mean,DMN_matched_ci95,DMN_u0_mean,DMN_u0_ci95,DMN_u12_mean,DMN_u12_ci95,DMN_u24_mean,DMN_u24_ci95,MND_matched_mean,MND_matched_ci95,MND_u0_mean,MND_u0_ci95,MND_u12_mean,MND_u12_ci95,MND_u24_mean,MND_u24_ci95\\
    1,47.71076796094958,0.07870570458239917,46.29107571377203,0.0816408580196827,50.80227558186421,0.07976391690144219,50.96344480663538,0.07837693105897277,47.300675660211304,0.0805322931706462,45.24018342372317,0.08561057220688847,50.78412173483235,0.08106177893434692,50.78732173057702,0.07899970526687548\\
    2,49.80184482121697,0.07857816454036633,49.187937174210184,0.0810108958750086,51.82639862817068,0.07899844836022502,51.39661401568697,0.07786421032744166,50.51027558005773,0.08003138676709412,49.767014076640976,0.08355652635607493,52.60449090044086,0.07962323175694887,51.43224478444227,0.07855116289527472\\
    3,50.70781402999391,0.078593733389166,50.368614056740824,0.08083795708038712,52.173844765023546,0.07828445097358283,51.549414008546336,0.07782189568898985,51.98744477207844,0.08011063327370178,51.706275552293434,0.08258952662963934,53.30652165660491,0.07932754514198949,51.76744477607883,0.07838736662744449\\
    4,51.21027556103008,0.07824248296617635,50.88762942742843,0.08057003365561169,52.37224475693243,0.07798297591548844,51.64479862676217,0.0777275165916331,52.89587550092203,0.07977932001158651,52.81636783474912,0.08129291915035632,53.61876779774061,0.07889664276906852,51.87347553778153,0.07836378275046409\\
    5,51.632183234955264,0.07838165104300016,51.335444796394846,0.08045639828843587,52.53759860693263,0.07813028931467556,51.72227555109904,0.07763370952192951,53.54867548784383,0.08039508669246158,53.49944472636168,0.08120126259820787,53.83002932683779,0.0791747958847138,51.95606015934394,0.0783546715706572\\
    6,51.90602939285911,0.07796429610477348,51.62036786531028,0.07993916564349171,52.59070629358293,0.07801289556343714,51.748306313489486,0.07757003277665708,54.06098316053931,0.08020021428712433,53.97464471698953,0.08112937705494795,53.98824470200216,0.07921468236031397,51.987383238375195,0.07865025954671936\\
}\crossnoisewide

\pgfplotsset{
    crossnoise axis/.style={
        scale only axis,
        width=3.25cm,
        height=1.8cm,
        y tick label style={/pgf/number format/.cd, fixed, fixed zerofill=false, precision=0},
        ymin=44.4, ymax=55.2,
        ytick={46,48,...,54},
        xmin=0.7, xmax=6.3,
        xtick={1,...,6},
        xlabel={$R$},
        xlabel style={yshift=6pt},
        tick label style={font=\footnotesize},
        label style={font=\footnotesize},
        tick align=inside,
        xtick pos=bottom,
        ytick pos=left,
        grid=major,
        grid style={line width=.2pt, draw=gray!35},
    },
}
\tikzset{
    cn matched/.style={black, solid, line width=\plotlinewidth, mark=o, mark options={solid}},
    cn u0/.style={black!80, dashed, line width=\plotlinewidth, mark=triangle, mark options={solid}},
    cn u12/.style={black!60, solid, line width=\plotlinewidth, mark=asterisk, mark size=3.5pt, mark options={solid}},
    cn u24/.style={black!40, dash dot, line width=\plotlinewidth, mark=diamond, mark size=2.5pt, mark options={solid}},
}
\newcommand{\cnplotwithci}[3]{%
    \addplot[name path=cnu#2, draw=none, mark=none, forget plot] table [x=R, y expr=\thisrow{#2_mean}+\thisrow{#2_ci95}] {\crossnoisewide};
    \addplot[name path=cnl#2, draw=none, mark=none, forget plot] table [x=R, y expr=\thisrow{#2_mean}-\thisrow{#2_ci95}] {\crossnoisewide};
    \addplot[fill=#3, opacity=0.25, draw=none, forget plot] fill between[of=cnu#2 and cnl#2];
    \addplot[#1] table [x=R, y=#2_mean] {\crossnoisewide};
}
\newcommand{\cnlegendentry}[1]{\tikz[baseline=-0.6ex]{\useasboundingbox (0,-0.08) rectangle (0.5,0.08); \draw[#1, mark indices={2}] plot coordinates {(0,0) (0.25,0) (0.5,0)};}}

\pgfplotstableread[col sep=comma, row sep=\\]{
    index,matched_k1_mean,matched_k1_ci-upper,matched_k1_ci-lower,matched_k3_mean,matched_k3_ci-upper,matched_k3_ci-lower,matched_k5_mean,matched_k5_ci-upper,matched_k5_ci-lower,u12_k1_mean,u12_k1_ci-upper,u12_k1_ci-lower,u12_k3_mean,u12_k3_ci-upper,u12_k3_ci-lower,u12_k5_mean,u12_k5_ci-upper,u12_k5_ci-lower\\
    1,0.6823599817305803,0.6899309696095897,0.674788993851571,0.8021599766612053,0.807908938941604,0.7964110143808066,0.836399976015091,0.8415025452442872,0.8312974067858947,0.6889999826848507,0.6959499445392959,0.6820500208304056,0.8103199763000012,0.816159295261535,0.8044806573384674,0.8413999759256839,0.8466928614007131,0.8361070904506548\\
    2,0.7083999807536602,0.7152928966098301,0.7015070648974903,0.8332799766361714,0.838734146890979,0.8278258063813637,0.869239975631237,0.8738786056266951,0.864601345635779,0.7203599810302258,0.7270026952415722,0.7137172668188794,0.8403599759340287,0.8455668922772841,0.8351530595907732,0.8721199761033058,0.8766415503039936,0.867598401902618\\
    3,0.6983199816048146,0.7052689975045202,0.6913709657051089,0.8239199759364129,0.8294216206482413,0.8184183312245844,0.8611599759757519,0.8659961561219381,0.8563237958295656,0.7191599806547165,0.7257867790134762,0.7125331822959569,0.8402799757122994,0.8455116418037903,0.8350483096208084,0.8711999762058258,0.8756829209121705,0.8667170314994811\\
    4,0.6771599830091,0.6841749031262351,0.6701450628919648,0.810999976247549,0.8165088662937993,0.8054910862012988,0.8537199758291244,0.858633192567265,0.8488067590909838,0.7151599805057048,0.7218024356369239,0.7085175253744858,0.8365999753773212,0.8419125660774707,0.8312873846771718,0.8676399750709534,0.8722365952873866,0.8630433548545201\\
    5,0.6491999835222959,0.6563163111642192,0.6420836558803726,0.7881599766016006,0.7938645577374437,0.7824553954657576,0.8331999755203724,0.8383702756462711,0.8280296753944737,0.7039599811136723,0.7106659077958384,0.6972540544315062,0.8253199761211872,0.8307132526303982,0.8199266996119763,0.8589199751615524,0.8636495626768224,0.8541903876462824\\
    6,0.6093999847173691,0.6168243341312578,0.6019756353034804,0.7542799783945083,0.7604713700668194,0.7480885867221972,0.8047199765145778,0.8103473686414251,0.7990925843877306,0.6825199829041958,0.6892946822061705,0.6757452836022211,0.8030399766266346,0.8086389792337605,0.7974409740195088,0.8390399758219719,0.8440694589298401,0.8340104927141037\\
    7,0.5551199866086245,0.5627924252849449,0.5474475479323041,0.7011199813783169,0.7077173380517919,0.6945226247048418,0.7565599787533284,0.76279393901947,0.7503260184871867,0.6516399840116501,0.6585384349261689,0.6447415330971313,0.7650399782955647,0.7709643024269361,0.7591156541641932,0.7997199760079384,0.8052664369673785,0.7941735150484983\\
    8,0.4808799877762794,0.48840700665429976,0.473352968898259,0.6361999845653772,0.6435403243091214,0.6288596448216329,0.6876799818277359,0.6941740083189585,0.6811859553365134,0.5999999857693911,0.6070271801628269,0.5929727913759553,0.7057599821090699,0.7120560748579575,0.6994638893601822,0.7369599792957305,0.7429112691825105,0.7310086894089506\\
    9,0.408239988438785,0.415291441336667,0.401188535540903,0.5457999861314893,0.5529024266922835,0.538697545570695,0.6047199845463037,0.6118133761305147,0.5976265929620928,0.5382399867326021,0.5453524110583521,0.5311275624068521,0.6245999840050935,0.6314986380412664,0.6177013299689207,0.6522799833714962,0.6588172227388951,0.6457427440040973\\
    10,0.3398799904286861,0.3466705305397042,0.333089450317668,0.4567999879270792,0.4638322536770259,0.4497677221771325,0.5121199867129326,0.5192798388680331,0.5049601345578321,0.4677999875098467,0.4747000671336066,0.4608999078860868,0.5408399865031243,0.5477718761138174,0.5339080968924311,0.5623999860882759,0.5691160797261025,0.5556838924504494\\
    11,0.2944799916669726,0.3005065786085333,0.28845340472541187,0.3785599891617894,0.3852220074756431,0.3718979708479357,0.4248799885585904,0.43168008285328996,0.4180798942638908,0.4054399888142943,0.41217942702126154,0.3987005506073271,0.4675199877843261,0.47415054042679555,0.4608894351418566,0.4800399871021509,0.4867122825903577,0.4733676916139441\\
    12,0.2534799931570887,0.25903889632397337,0.24792108999020399,0.3143999915495515,0.3208785073871083,0.3079214757119947,0.3524399900510907,0.35880695759565323,0.3460730225065282,0.3544399900361895,0.3607887824450315,0.34809119762734747,0.404199988566339,0.4106115436194607,0.3977884335132173,0.4161199879348278,0.422503014662532,0.4097369612071236\\
    13,0.2329999938681721,0.2380544381705762,0.227945549565768,0.271599993057549,0.2770789694850112,0.2661210166300868,0.2961599920243025,0.3020555383796435,0.2902644456689615,0.3147199915200472,0.3207269745576562,0.3087130084824382,0.3499999904334545,0.3560705503877143,0.34392943047919466,0.3641599895432591,0.3702354501453045,0.35808452894121373\\
    14,0.2183199941515922,0.2233560795410555,0.2132839087621289,0.245519993327558,0.2509431858852839,0.2400968007698321,0.2601999929100275,0.2655622174920559,0.2548377683279991,0.2811999926716089,0.2869157235041707,0.27548426183904706,0.306839991427958,0.3125490827806905,0.30113090007522547,0.3187599914595485,0.32439609471768877,0.3131238882014082\\
}\kprimetable
\pgfplotsset{
    matched/.style={mark=o},
    u12/.style={mark=asterisk, mark size=3.5pt},
    k1/.style={green!80!black},
    k3/.style={blue},
    k5/.style={red},
    r1/.style={dotted},
    r6/.style={solid},
}
\newcommand{\addplotwithci}[3]{%
    \addplot[name path=u#1, draw=none, forget plot] table [x=index, y=#1_ci-upper] {\kprimetable};
    \addplot[name path=l#1, draw=none, forget plot] table [x=index, y=#1_ci-lower] {\kprimetable};
    \addplot[fill=#2, opacity=0.15, draw=none, forget plot] fill between[of=u#1 and l#1];
    \addplot[#3] table [x=index, y=#1_mean] {\kprimetable};
}
\newcommand{\addplotstyle}[1]{\addplot[#1, line width=\plotlinewidth, forget plot, draw=none, mark options={draw=none}] coordinates {(-0.1,-0.1) (-0.1,-0.1)};\label{pl:#1}}

\newsavebox\repbox
\savebox\repbox{\begin{tikzpicture}[inner sep=0pt, baseline=(base)]
   \coordinate (base) at (0,-3pt);
   \node[blue, circle, draw, inner sep=1pt] {1};
\end{tikzpicture}}
\def\repsymb{\usebox{\repbox}}

\newsavebox\repboxbold
\savebox\repboxbold{\begin{tikzpicture}[inner sep=0pt, baseline=(base)]
   \coordinate (base) at (0,-3pt);
   \node[blue, circle, draw, inner sep=1pt, line width=1.2pt] {\textbf{1}};
\end{tikzpicture}}
\def\repsymbbold{\usebox{\repboxbold}}

\newsavebox\mixbox
\savebox\mixbox{\begin{tikzpicture}[inner sep=0pt, baseline=(base)]
   \coordinate (base) at (0,-3pt);
   \node[orange!80!black, circle, draw, inner sep=1pt] {2};
\end{tikzpicture}}
\def\mixsymb{\usebox{\mixbox}}

\newsavebox\mixboxbold
\savebox\mixboxbold{\begin{tikzpicture}[inner sep=0pt, baseline=(base)]
   \coordinate (base) at (0,-3pt);
   \node[orange!80!black, circle, draw, inner sep=1pt, line width=1.2pt] {\textbf{2}};
\end{tikzpicture}}
\def\mixsymbbold{\usebox{\mixboxbold}}

\begin{document}

\title{Noise-Robust N-way K-shot Acoustic Event Classification\\ with Multi-Condition Support Set and Shot Repetition}

\name{Julian Miguel von Aspern$^{\star}$\orcidlink{0009-0007-7725-776X} \quad Bruno Defraene$^{\dagger}$\orcidlink{0009-0002-7460-3341} \quad Anastasios Vafeiadis$^{\dagger}$\orcidlink{0000-0003-1102-5708} \quad Tim Fingscheidt$^{\star}$\orcidlink{0000-0002-8895-5041}}
\address{
  $^{\star}$ Institute for Communications Technology, Technische Universität Braunschweig \\
  Schleinitzstraße 22, 38106 Braunschweig, Germany \\
  $^{\dagger}$ NXP Semiconductors, Interleuvenlaan 80, 3001 Leuven, Belgium \\
  \texttt{\footnotesize\{julian.kabus, t.fingscheidt\}@tu-bs.de; \{bruno.defraene, anastasios.vafeiadis\}@nxp.com}
}

\maketitle

\ninept
{\scriptsize \noindent NOTE: This work has been submitted to the IEEE for possible publication. Copyright may be transferred without notice, after which this version may no longer be accessible.}
\vspace{-6pt}

\begin{abstract}
\vspace{-5pt}

In few-shot learning, including N-way K-shot classification, there is limited research regarding acoustic event classification under realistic background noise conditions. In this paper, we propose two shot augmentation techniques towards noise-robust few-shot classification, along with a framework and a useful measure to quantify the performance of classification systems on N-way K-shot classification tasks under various noisy conditions. First, we apply multi-condition training to the support set by mixing shots with noise at signal-to-noise ratios (SNRs) drawn from a sampling distribution, of which we systematically compare 12. Second, we present a shot repetition strategy to further increase noise variance in the support set, without needing more clean shots. We extensively evaluate SNR sampling strategies using six N-way K-shot classification systems and perform ablations, including two signal datasets, noise domain mismatch (cross-noise) experiments, and shot repetition ablations on the strongest system. We find that one sampling strategy is consistently at or near the best for all six systems and both signal datasets within our evaluated SNR range. Further, we demonstrate that using shot repetition in addition to SNR sampling can yield better performance while simultaneously requiring even fewer unique shots than just using SNR sampling.
\end{abstract}


\vspace{-5pt}
\section{Introduction}
\vspace{-5pt}
N-way K-shot classification is a task type with $N$ target classes. Each task is defined by its support and its query set \cite{Koch2015, Vinyals2016, Snell2017}. The support set contains $K$ examples (shots) per target class and represents the task-specific training data, whereas the query set contains queries for the classification system to classify. Research in this field is motivated by the impracticality of collecting or creating many training examples in some deployments
\cite{Wang2020g, Zhuang2024}.

A dominant approach is to utilize a frozen encoder model in the classification system, pre-trained on non task-specific data
\cite{Elizalde2023, Tian2020, Dhillon2020}.
These encoders are most often used as embedding systems to transform each input into a lower dimension representation in its embedding space. The intuition is that a well-structured embedding space generalizes well, even to previously unseen classes
\cite{Luo2019, Tian2020}.

An audio classification system implemented in a product is likely to be confronted with audio that is subject to distortions
\cite{Won2017, Imran2021}.
These may originate from acoustic background noise, resulting in highly variable SNRs with regard to specific target signals. While the resilience to additive noise has long been studied in conventional audio classification tasks
, e.g., by multi-condition training \cite{Lippmann1987, Hirsch2000},
there is only limited work on this regarding N-way K-shot audio classification systems.

To our knowledge, there are only two works that evaluate N-way K-shot classification systems on noisy queries, while mixing noise into the shots according to some SNR sampling strategy.
Chen et al. \cite{Chen2025} use real-world noise with SNR $\in[20,30]$ dB for queries and shots (equivalent to $\MC{U}(25,\!5)$ in our notation). However, with this setup, shots and queries are subject to the same noise at the same SNR conditions, assuming privileged knowledge of noise distributions.
Wang et al. \cite{Wang2021a} use SNR $\in[-5,20]$ dB for queries and either SNR $\in\{-5,0,5\}$ or SNR $\in\{10,15,20\}$ for shots (comparable to $\MC{U}(0,\!5)$ and $\MC{U}(15,\!5)$ in our notation, respectively), comparing these two SNR sampling strategies over binned query SNRs. However, they only use Brownian noise, and the two SNR sampling strategies do not allow for an exhaustive overview.
In the related task type \textit{acoustic event detection}, Hoffman et al. \cite{Hoffman2025} inject noise into both support and query scenes via a sampled SNR distribution for training. However, they do not test on controlled noisy conditions.

In this work, we introduce an experimental framework adapting the MetaAudio benchmark \cite{Heggan2022} and a new measure for the performance of any classification system on audio N-way K-shot classification tasks over a wide range of query SNRs. We propose two complementary approaches to enhance noise robustness in N-way K-shot classification systems by strategically modifying the support set. First, we apply multi-condition training \cite{Lippmann1987, Hirsch2000} to the support set, using an effective SNR sampling strategy for mixing shots with noise, even considering noise domain mismatches between support and query noise (cross-noise). Crucially, this approach operates without privileged knowledge like the query SNR. Second, we significantly increase noise diversity in the support set by mixing each (clean) shot with different background noise using SNRs sampled from an SNR sampling strategy, thereby creating multiple augmented versions of each sampled shot. Through extensive evaluation, we show that our methods enable N-way K-shot audio classification systems to achieve superior performance with fewer unique shots.

\vspace{-5pt}
\section{Methods}
\vspace{-5pt}

\begin{figure}[t!]
    \begin{center}
    \begin{tikzpicture}[ inner sep=1.2pt, align=center]

    \node [cylinder, shape border rotate=90, draw, minimum width=60pt, aspect=0.08, draw, fill=green!40, anchor=west, yshift=0pt,font=\linespread{0}\selectfont] (supportset) at (0pt,0) {Support set $\MC{D}^{\MRM{S}}_t$\\\vspace{-0pt}};
    \node[rectangle, draw, below=15pt of supportset, text=blue] (shotrepetition) {Shot Repetition};
    \node[blue, circle, draw, left=3pt of shotrepetition.west] {1};
    \draw[-triangle 60] (supportset) to node[right, xshift=3pt] {$x_{n,k}(\nu), ~n\in\MC{N}, k\in\MC{K}$} (shotrepetition);
    \node[rectangle, draw, below=15pt of shotrepetition, fill=gray!30, font=\linespread{0}\selectfont] (noisemixing) {Noise Mixing\\(cf. Fig. \ref{fig:noisemixing})};
    \draw[-triangle 60] (shotrepetition) to node[right, xshift=3pt] {$x_{n,k,r}(\nu), ~n\in\MC{N}, k\in\MC{K}, r\in\MC{R}$} (noisemixing);
    \node[draw, text=orange!80!black, left=25pt of noisemixing, font=\linespread{0}\selectfont] (snrsamplingstrat) {SNR\\sampling};
    \node[orange!80!black, circle, draw, above=3pt of snrsamplingstrat.north] {2};
    \draw[-triangle 60] ($(snrsamplingstrat.east) + (0,0pt)$) to node[above, xshift=-0pt, yshift=3pt] {SNR} ($(noisemixing.west) + (0,0pt)$);
    \node [cylinder, shape border rotate=90, draw, minimum width=20pt, aspect=0.08, draw,font=\linespread{0}\selectfont, right=44pt of noisemixing] (noiseset) {$\MC{D}^\TAG{DS}_t$\\\vspace{-0pt}};
    \node[right=3pt of noiseset, yshift=1pt, align=left, font=\linespread{0}\selectfont] {Support\\noise files};
    \draw[-triangle 60] ($(noiseset.west) + (0,0pt)$) to node [above, pos=0.42] {$d_{n,k,r}(\nu)$} ($(noisemixing.east) + (0,0pt)$);
    \node [cylinder, shape border rotate=90, draw, minimum width=60pt, aspect=0.04, draw, fill=green!40, yshift=0pt,font=\linespread{0}\selectfont, below=15pt of noisemixing] (modsupportset) {Multiple noise condition support set $\hat{\MC{D}}^{\MRM{S}}_t$\\\vspace{-1pt}};
    \draw[-triangle 60] (noisemixing) to node[right, xshift=3pt] {$y_{n,k,r}(\nu), ~n\in\MC{N}, k\in\MC{K}, r\in\MC{R}$} (modsupportset);
    \end{tikzpicture}
    \end{center}
    \vspace{-8pt}
    \caption{Overview of the \textbf{two proposed methods} \repsymb, \mixsymb\ to modify an N-way K-shot task $t$'s support set $\MC{D}^\TAG{S}_t$. \label{fig:method}}
\end{figure}
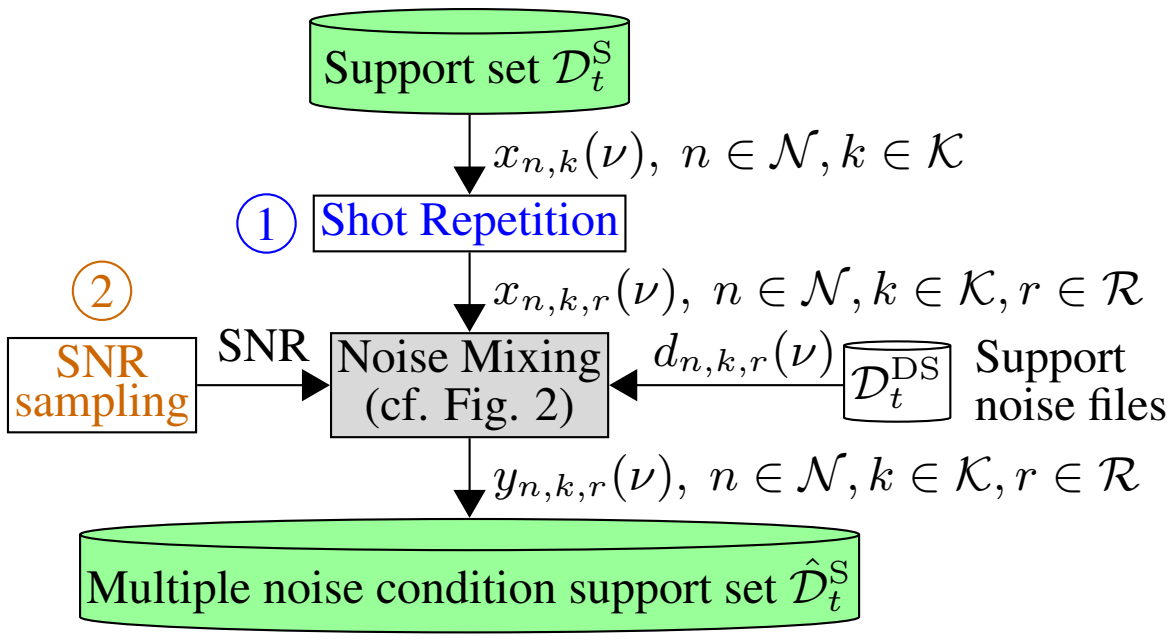

Figure \ref{fig:method} illustrates how the two proposed methods convert a given support set $\MC{D}_t^\TAG{S}$ for an N-way K-shot classification task indexed by $t$ into a multiple noise condition support set $\hat{\MC{D}}^{\MRM{S}}_t$. The original support set $\MC{D}_t^\TAG{S}$ contains $K$ shots for each of the $N$ classes in the task, i.e., each file can be indexed using $n\!\in\!\MC{N}\!=\!\settf[N][1,2]$ for the class and $k\!\in\!\MC{K}\!=\!\settf[K][1,2]$ for the shot. Each shot is repeated $R$ times (shot repetition \repsymb), with a single repetition indexed by $r\!\in\!\MC{R}\!=\!\settf[R][1,2]$, and $R\!=\!1$ if shot repetition is not used. Finally, each shot repetition $x_{n,k,r}(\nu)\!=\!x_{n,k}(\nu)$ for all $n\!\in\!\MC{N}, k\!\in\!\MC{K}, r\!\in\!\MC{R}$, is subject to noise mixing, turning it into an individual augmented version $y_{n,k,r}(\nu)$ of the original shot $x_{n,k}(\nu)$. Index $\nu$ is the audio sampling index. Instead of the original $\MC{D}^\TAG{S}_t$, the multiple noise condition support set $\hat{\MC{D}}^\TAG{S}_t$ is used by the N-way K-shot classification system. We propose an SNR sampling strategy \mixsymb\ that performs best across various query SNR conditions. Noise files $d_{n,k,r}(\nu)$ are sampled from task $t$'s support noise set $\MC{D}^\TAG{DS}_t$.

\subsection{Proposed Shot Repetition Strategy \texorpdfstring{\repsymb}{(1)}}

As a first step shown in Figure \ref{fig:method}, \textit{we increase the effective number of shots without the need to record more shots.} The number of per-class sampled shots $K$ and the number of per-class augmented shots $K'\geq K$ are related via the repetition factor $R\in\mathbb{N}$ as

\begin{equation}
    K' = R \cdot K\text{.} \label{eq:repetitionfactor}
\end{equation}

\subsection{Proposed SNR Sampling Strategies \texorpdfstring{\mixsymb}{(2)}}
\label{subsec:snrsamplingstrat}
With a {\sf Clean} SNR sampling strategy, the mixing SNR is always $\infty$, so no shot noise mixing is performed. A {\sf Matched} SNR sampling strategy means that within each task the shots are mixed at the same SNR level as the queries, assuming privileged knowledge. Our SNR sampling strategies sample SNR values from a defined probability density function, which may be a normal distribution $\MC{N}(\mu,\sigma)$ with mean $\mu$ and standard deviation $\sigma$, or a uniform distribution $\MC{U}(a, b)$, sampling numbers in $[a-b, a+b]$. This notation facilitates comparisons between similar normal and uniform distributions.

\section{Experimental Setup}

\subsection{Our Noisy Audio Framework}

To evaluate systems on N-way K-shot classification tasks in various noise conditions, we introduce background noise into the existing MetaAudio benchmark \cite{Heggan2022}. In a benchmarking run of MetaAudio, a selected encoder model is used to embed the shots and queries of each of $T$ N-way K-shot classification tasks sampled from a weakly labeled multi-class dataset. Each task's query set contains $Q$ queries per class. In each benchmark run, we use $T=1,\!000$ and $N\!=Q\!=5$.

Per task $t\in\MC{T}\!=\!\settf[T][1]$, one classifier is created that receives as input the encoder model's embeddings and produces $N$ class logits, with argmax deciding the label. We consider two options. The first is a trained linear layer (\texttt{+L}) without bias weights, MetaAudio's default, the second a prototypical classifier (\texttt{+P}), akin to Snell et al. \cite{Snell2017}. The linear layer is trained on the embedded shots, before predicting labels for the embedded $Q$ queries per class. Training is performed over 20 learning steps (each learning step containing all embedded shots) using the Adam optimizer \cite{Kingma2015}, cross-entropy loss, and one-hot vectors as targets. The learning rate is set to $10^{-2}$ with a reduction on plateau schedule that divides the learning rate by 5 if the loss has not decreased for 5 learning steps. For the prototypical classifier (\texttt{+P}), the embeddings of each class' shots are averaged to produce a class prototype each, with the negative Euclidean distances between a query embedding and the class prototypes used as logits.

In our framework, each run has an additional query SNR parameter. For each task $t$, a set of noise files $\MC{D}^\TAG{D}$ is evenly and randomly split into support noise files $\MC{D}^\TAG{DS}_t$ and query noise files $\MC{D}^\TAG{DQ}_t$, where $\MC{D}^\TAG{DS}_t\cap\MC{D}^\TAG{DQ}_t=\varnothing$. For cross-noise experiments, we adopt the notation $\MC{D}^\TAG{A\rightarrow B}$, where $\MC{D}_t^\TAG{DS}=\MC{D}^\TAG{A}$ are the support noise files, $\MC{D}_t^\TAG{DQ}=\MC{D}^\TAG{B}$ are the query noise files. Before the queries are transformed into the embedding space by the frozen encoder model, the queries are mixed with query noise files, using the defined query SNR. The mixing procedure is further explained in Section \ref{subsec:noisemixing}.

\subsection{Datasets and Metrics}
\begin{table}[t!]
    \centering
    \caption{\textbf{Datasets} used, with signal dataset splits following \cite{Heggan2022}.\vspace*{-2mm}
    }
    \label{tab:datasets}
    \setlength{\tabcolsep}{1.5pt}
    \renewcommand{\arraystretch}{0.5}

    \begin{tabular}{c|lr|rrr}
        \toprule
             Use & Name && \#classes & \#files & Duration (h) \\
         \midrule
             \multirow{6}{*}[-8pt]{\begin{tabular}{c}
            Signal\\
            $\bigl(\MC{D}_t^\TAG{S}$, $\MC{D}_t^\TAG{Q}\bigr)$
             \end{tabular}} & $\MC{D^\TAG{ESC50}}$ & \cite{Piczak2015} & $50$ & $2,000$ & $2.78$ \\
             & \quad$\MC{D^\TAG{e,dev}}$ & \cite{Heggan2022} & $40$ & $1,600$ & $2.22$ \\
             & \quad$\MC{D^\TAG{e,test}}$ & \cite{Heggan2022} & $10$ & $400$ & $0.56$ \\       \cmidrule{2-6} \stz
    & $\MC{D^\TAG{Kaggle18}}$ & \cite{Fonseca2018} & $41$ & $11,073$ & $20.17$ \\
    & \quad$\MC{D^\TAG{k,dev}}$ & \cite{Heggan2022} & $34$ & $9,384$ & $17.14$ \\

         \midrule
             \multirow{4}{*}[-3pt]{\begin{tabular}{c}
            Noise\\
            $\bigl(\MC{D}_t^\TAG{DS}$, $\MC{D}_t^\TAG{DQ}\bigr)$
             \end{tabular}}
             & $\MC{D}^\TAG{QUT}$ & \cite{Dean2010} & $-$ & $20$ & $13.58$\\
             & $\MC{D}^\TAG{QUT\text{-}cut}$ && $-$ & $22$ & $13.06$\\
             & $\MC{D}^\TAG{DEMAND}$ & \cite{Thiemann2013} & $-$ & $18$ & $1.50$ \\
             & $\MC{D}^\TAG{MN}$ & \cite{Snyder2015} & $-$ & $930$ & $6.23$ \\

        \bottomrule
    \end{tabular}
\end{table}

\begin{table*}[t!]
    \centering
    \caption{Area-under-SNR curve (AUSNRC) (\%) performance of few-shot classification systems using different \textbf{SNR sampling strategies} \mixsymbbold\ on 5-way K-shot classification tasks, averaged over $K\in\settf[5][1,2]$ with pooled 95\% confidence intervals. Here, shot repetition is not used ($R=1$). The best value per column is \textbf{bold}, second best \underline{underlined}, third best \uwave{wavy underlined}.}
    \label{tab:mixresults}
    \setlength{\tabcolsep}{1.2pt}
    \renewcommand{\arraystretch}{0.5}
    \microtypecontext{tracking=tighttable}

    \begin{tabular}{c|l|rrrrrr|r|r|r|r}
             \toprule
             \multicolumn{2}{l|}{Noise} & \multicolumn{7}{c|}{$\MC{D}^\TAG{D}$} & \multicolumn{1}{c|}{$\MC{D}^\TAG{D\rightarrow MN}$} & \multicolumn{1}{c|}{$\MC{D}^\TAG{MN\rightarrow D}$} & \multirow[b]{3}{*}[+2pt]{\makecell[l]{\textls{Avg.}\\\textls{rank$\downarrow$}}} \\
             \cline{1-11}
             \multicolumn{2}{l|}{\stz Signal} & \multicolumn{6}{c|}{$\MC{D}^\TAG{e, dev}$} & \multicolumn{1}{c|}{$\MC{D}^\TAG{k, dev}$} & \multicolumn{2}{c|}{$\MC{D}^\TAG{e, dev}$} & \\
             \cline{1-11}
             \multicolumn{2}{l|}{\stz System} & \textls{\texttt{MTP+L}\!\cite{Heggan2023}} & \textls{\texttt{MTP+P}\!\cite{Heggan2023}} & \textls{\texttt{HBA+L}\!\cite{Quatra2024}} & \textls{\texttt{HBA+P}\!\cite{Quatra2024}} & \textls{\texttt{HBS+L}\!\cite{Hsu2021}} & \textls{\texttt{HBS+P}\!\cite{Hsu2021}} & \multicolumn{3}{c|}{\textls{\texttt{MTP+L}\!\cite{Heggan2023}}} & \\
             \midrule
            \multirow{14}{*}[-20pt]{\rotatebox{90}{SNR Sampling Strategy}} & {\sf Clean} & $50.31^{\pm 0.09}$ & $50.06^{\pm 0.09}$ & $44.48^{\pm 0.09}$ & $42.44^{\pm 0.09}$ & $41.81^{\pm 0.08}$ & $40.85^{\pm 0.08}$ & $38.08^{\pm 0.08}$ & $48.69^{\pm 0.09}$ & $48.11^{\pm 0.09}$ & $11.7$ \\
           & {\sf Matched} & $54.30^{\pm 0.09}$ & $54.00^{\pm 0.09}$ & $47.27^{\pm 0.10}$ & $45.00^{\pm 0.09}$ & $43.30^{\pm 0.09}$ & $41.87^{\pm 0.09}$ & $40.92^{\pm 0.09}$ & $47.71^{\pm 0.09}$ & $47.30^{\pm 0.09}$ & $9.2$ \\
           & $\MC{N}$(0,6) & $52.72^{\pm 0.10}$ & $52.58^{\pm 0.10}$ & $45.64^{\pm 0.10}$ & $43.24^{\pm 0.09}$ & $40.77^{\pm 0.09}$ & $39.27^{\pm 0.09}$ & $38.54^{\pm 0.09}$ & $45.73^{\pm 0.09}$ & $44.94^{\pm 0.10}$ & $11.4$ \\
           & $\MC{N}$(0,12) & $50.48^{\pm 0.10}$ & $50.18^{\pm 0.10}$ & $44.14^{\pm 0.10}$ & $41.86^{\pm 0.09}$ & $39.73^{\pm 0.09}$ & $38.36^{\pm 0.09}$ & $37.35^{\pm 0.09}$ & $44.11^{\pm 0.09}$ & $43.74^{\pm 0.10}$ & $13.8$ \\
           & $\MC{N}$(12,6) & ${\underline{56.79}}^{\pm 0.09}$ & ${\underline{56.88}}^{\pm 0.09}$ & \uwave{49.29}$^{\pm 0.10}$ & \uwave{47.11}$^{\pm 0.09}$ & ${\underline{44.92}}^{\pm 0.09}$ & ${\underline{43.67}}^{\pm 0.09}$ & ${\underline{42.45}}^{\pm 0.09}$ & $50.50^{\pm 0.09}$ & $50.50^{\pm 0.09}$ & $\underline{3.0}$ \\
           & $\MC{N}$(12,12) & $55.09^{\pm 0.10}$ & $55.03^{\pm 0.10}$ & $48.04^{\pm 0.10}$ & $45.96^{\pm 0.09}$ & $43.62^{\pm 0.09}$ & $42.25^{\pm 0.09}$ & $40.99^{\pm 0.09}$ & $49.04^{\pm 0.09}$ & $49.13^{\pm 0.09}$ & $7.4$ \\
           & $\MC{N}$(24,6) & $54.98^{\pm 0.09}$ & $55.21^{\pm 0.09}$ & $49.21^{\pm 0.09}$ & $47.09^{\pm 0.09}$ & $44.48^{\pm 0.09}$ & $43.51^{\pm 0.08}$ & $41.73^{\pm 0.09}$ & ${\underline{50.89}}^{\pm 0.09}$ & \uwave{50.73}$^{\pm 0.09}$ & $4.4$ \\
           & $\MC{N}$(24,12) & $54.89^{\pm 0.09}$ & $54.92^{\pm 0.09}$ & $48.62^{\pm 0.09}$ & $46.61^{\pm 0.09}$ & $44.24^{\pm 0.09}$ & $43.23^{\pm 0.09}$ & $41.36^{\pm 0.09}$ & $50.50^{\pm 0.09}$ & $50.33^{\pm 0.09}$ & $6.9$ \\
           & $\MC{U}$(0,6) & $53.68^{\pm 0.10}$ & $53.49^{\pm 0.10}$ & $46.06^{\pm 0.10}$ & $43.66^{\pm 0.10}$ & $41.18^{\pm 0.09}$ & $39.75^{\pm 0.09}$ & $39.23^{\pm 0.09}$ & $46.29^{\pm 0.09}$ & $45.24^{\pm 0.10}$ & $10.4$ \\
           & $\MC{U}$(0,12) & $52.19^{\pm 0.10}$ & $51.97^{\pm 0.10}$ & $45.29^{\pm 0.10}$ & $43.07^{\pm 0.10}$ & $40.67^{\pm 0.09}$ & $39.16^{\pm 0.09}$ & $38.52^{\pm 0.09}$ & $45.15^{\pm 0.09}$ & $44.49^{\pm 0.10}$ & $12.4$ \\
           & $\MC{U}$(12,6) & ${\bm{57.30}}^{\pm 0.09}$ & ${\bm{57.35}}^{\pm 0.09}$ & ${\bm{49.63}}^{\pm 0.10}$ & ${\bm{47.38}}^{\pm 0.09}$ & ${\bm{45.39}}^{\pm 0.09}$ & ${\bm{44.08}}^{\pm 0.09}$ & ${\bm{42.82}}^{\pm 0.09}$ & $50.80^{\pm 0.09}$ & ${\underline{50.78}}^{\pm 0.09}$ & $\bm{1.4}$ \\
           & $\MC{U}$(12,12) & \uwave{56.62}$^{\pm 0.09}$ & \uwave{56.71}$^{\pm 0.09}$ & $49.24^{\pm 0.10}$ & $46.96^{\pm 0.09}$ & \uwave{44.88}$^{\pm 0.09}$ & \uwave{43.55}$^{\pm 0.09}$ & \uwave{42.27}$^{\pm 0.09}$ & $50.20^{\pm 0.09}$ & $50.18^{\pm 0.09}$ & $4.3$ \\
           & $\MC{U}$(24,6) & $54.91^{\pm 0.09}$ & $55.23^{\pm 0.09}$ & ${\underline{49.34}}^{\pm 0.09}$ & ${\underline{47.21}}^{\pm 0.09}$ & $44.43^{\pm 0.09}$ & $43.46^{\pm 0.08}$ & $41.83^{\pm 0.09}$ & ${\bm{50.96}}^{\pm 0.08}$ & ${\bm{50.79}}^{\pm 0.09}$ & \uwave{3.7} \\
           & $\MC{U}$(24,12) & $55.01^{\pm 0.09}$ & $55.20^{\pm 0.09}$ & $49.21^{\pm 0.09}$ & $47.10^{\pm 0.09}$ & $44.46^{\pm 0.09}$ & $43.49^{\pm 0.08}$ & $41.76^{\pm 0.09}$ & \uwave{50.87}$^{\pm 0.09}$ & $50.73^{\pm 0.09}$ & $4.8$ \\
            \bottomrule

        \end{tabular}%
\end{table*}

Table \ref{tab:datasets} shows the datasets used in this paper. ESC50 \cite{Piczak2015} and Kaggle18 \cite{Fonseca2018} splits follow \cite{Heggan2022} (there, $\MC{D}^{\cdot, \TAG{dev}}$ and $\MC{D}^{\cdot, \TAG{test}}$ were called ``Meta-train'' and ``test'', respectively). Note that the classes in $\MC{D}^{\TAG{e, dev}}$ and $\MC{D}^{\TAG{e, test}}$ are disjoint and accordingly also their audio files are disjoint, with $\MC{D^\TAG{e, dev}}\cup\MC{D^\TAG{e, test}}=\MC{D^\TAG{ESC50}}$. We remove distorted sections of the QUT noise dataset $\MC{D}^\TAG{QUT}$ \cite{Dean2010} where the microphone fell over or a frequency sweep is performed. By doing so, one of the audio files is split into three parts, resulting in $22$ audio files (formerly $20$ audio files), thereby creating a new dataset $\MC{D}^\TAG{QUT\text{-}cut}$. We utilize $\MC{D}^\TAG{QUT\text{-}cut}\cup\MC{D}^\TAG{DEMAND}=\MC{D}^\TAG{D}$ as our standard noise dataset. We use the MUSAN dataset's \cite{Snyder2015} noise files $\MC{D}^\TAG{MN}$ for noise domain mismatch (cross-noise) experiments. While $\MC{D}^\TAG{D}$ contains ambient noise, $\MC{D}^\TAG{MN}$ contains ambient noise and a large portion of noise events, making it more diverse and a good second dataset for our cross-noise experiments. For all signal and noise datasets, we only use the first audio channel and resample to 16kHz.

Under a specific query $\textit{SNR}\in\MC{M}=\{18, 15, 12, ..., -18\}$ dB, in total $|\MC{M}|\!=\!13$ SNRs, we utilize the top-1 classification accuracy (ACC). One ACC$_{\textit{SNR},t}$ value is calculated for each \textit{SNR}$\ \in\MC{M}$ and task $t\in\MC{T}$. By averaging over the tasks, an SNR-specific
\begin{equation}
    \text{ACC}_{\textit{SNR}} = \frac{1}{T}\SUM_{t\in\MC{T}} \text{ACC}_{\textit{SNR},t}\label{eq:benchmarkmetric}
\end{equation}
is derived.
Further, we propose an area-under-SNR curve (AUSNRC) \textit{to represent a model's multi-condition noise performance as}
\begin{equation}
    \text{AUSNRC}=\frac{1}{|\MC{M}|}\sum_{\textit{SNR}\in\MC{M}}\text{ACC}_{\textit{SNR}}\text{.} \label{eq:ausnrc}
\end{equation}
Using unweighted, linear averaging over SNR conditions, AUSNRC reflects practical deployment conditions like a silent meeting room, or a noisy industry environment, without emphasizing either one.

\subsection{Noise Mixing Procedure}
\label{subsec:noisemixing}

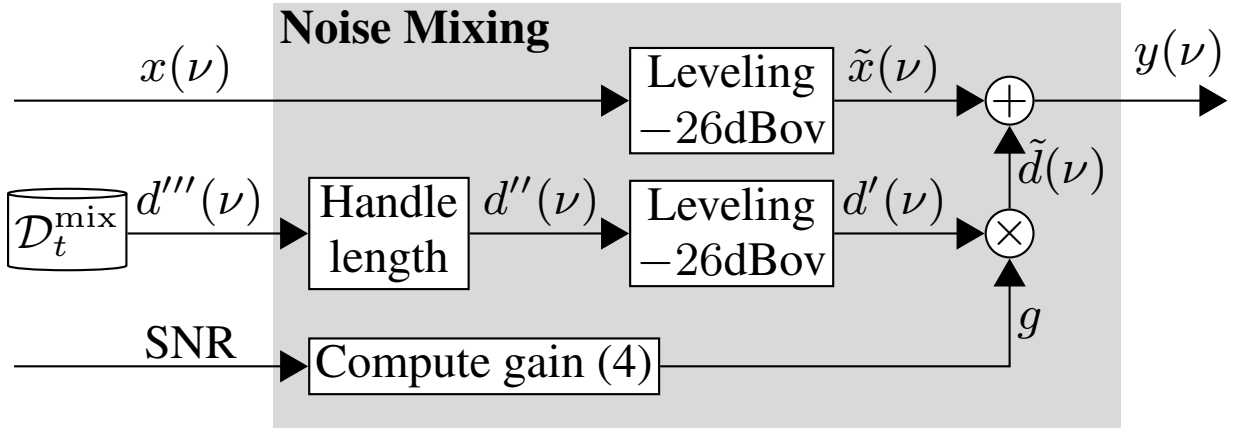
\begin{figure}[t!]
    \centering
    \begin{tikzpicture}[ inner sep=1.2pt, align=center]
    \coordinate (zero) at (0,0) ;

    \node [cylinder, shape border rotate=90, draw, minimum width=20pt, aspect=0.08, draw, xshift=10pt,font=\linespread{0}\selectfont] (noiseset) at (0pt,0) {$\MC{D}^\TAG{mix}_t$\\\vspace{-0pt}};
    \node[rectangle, draw, fill=white, minimum width=30pt, right=34pt of noiseset] (handlelength) {Handle\\length};
    \draw[-triangle 60] (noiseset) to node[pos=0.4, above] {$d'''(\nu)$} (handlelength);
    \node[rectangle, draw, fill=white, minimum width=30pt, right=30pt of handlelength] (noiselevelling) {Leveling\\$-26$dBov};
    \draw[-triangle 60] (handlelength) to node[above, pos=0.45] {$d''(\nu)$} (noiselevelling);
    \node[circle, minimum size=9pt, fill=white, text=black, draw, inner sep=-1.3pt] (noisetimes) at ($(noiselevelling.east) + (33pt,0)$) {$\times$};
    \draw[-triangle 60] (noiselevelling) to node[above, pos=0.4] {$d'(\nu)$} (noisetimes);

    \node[rectangle, draw, fill=white, minimum width=30pt, below=25pt of handlelength.west, anchor=west] (computegain) {Compute gain (\ref{eq:mixgain})};
    \draw[-triangle 60] ($(zero |- computegain)$) to node[above, pos=0.6] {SNR} (computegain);
    \draw[-triangle 60] (computegain) -| node[right, pos=0.7] {$g$} (noisetimes);

    \node[rectangle, draw, fill=white, minimum width=30pt, above=25pt of noiselevelling.west, anchor=west] (signallevelling) {Leveling\\$-26$dBov};
    \draw[-triangle 60] ($(zero |- signallevelling.west) + (0,0)$) to node[above, anchor=south, pos=0.28] {$x(\nu)$} (signallevelling.west);
    \node[circle, minimum size=9pt, fill=white, text=black, draw, inner sep=-1.3pt] (plus) at ($(noisetimes |- signallevelling.east)$) {$+$};
    \draw[-triangle 60] (signallevelling) to node[above, yshift=0pt, pos=0.4] {$\tilde{x}(\nu)$} (plus);
    \draw[-triangle 60] (noisetimes) to node[right] {$\tilde{d}(\nu)$} (plus);

    \draw[-triangle 60] (plus) to node[pos=1, above, xshift=-9pt, yshift=3pt] {$y(\nu)$} +(41pt, 0);

    \begin{scope}[on background layer]
       \node[shape=rectangle, fit={($(handlelength.west |- computegain.south) + (-5.3pt,-5pt)$) ($(plus.east |- signallevelling.north) + (15pt,7pt)$)}, fill=gray!30] (rect) {};
    \end{scope}
    \node[anchor=north west] at (rect.north west) {\textbf{Noise Mixing}};

    \end{tikzpicture}
    \vspace{-0pt}
    \caption{Our \textbf{noise mixing}, either for a query audio $x(\nu)$, where $\MC{D}^\TAG{mix}_t=\MC{D}_t^\TAG{DQ}$ and SNR is the defined query SNR, or for a shot repetition $x(\nu)=x_{n,k,r}(\nu)$ from Fig. \ref{fig:method}, where $\MC{D}^\TAG{mix}_t=\MC{D}_t^\TAG{DS}$ and SNR is determined by the SNR sampling strategy (cf. Section \ref{subsec:snrsamplingstrat}). \label{fig:noisemixing}}
\end{figure}

\begin{figure}[t!]
    \centering
    \begin{subfigure}[b]{0.52\linewidth}
        \centering
        \begin{tikzpicture}
        \begin{axis}[
            crossnoise axis,
            ylabel={AUSNRC (\%)},
            ylabel style={yshift=-4pt},
        ]
            \cnplotwithci{cn matched}{DMN_matched}{black}
            \cnplotwithci{cn u0}{DMN_u0}{black!80}
            \cnplotwithci{cn u24}{DMN_u24}{black!40}
            \cnplotwithci{cn u12}{DMN_u12}{black!60}
        \end{axis}
        \end{tikzpicture}
        \vspace{-3pt}
        \caption{\normalsize$\MC{D}^\TAG{D\rightarrow MN}$}
        \label{subfig:crossnoisekavga}
    \end{subfigure}
    \hfill
    \begin{subfigure}[b]{0.46\linewidth}
        \centering
        \begin{tikzpicture}
        \begin{axis}[
            crossnoise axis,
            yticklabels={},
        ]
            \cnplotwithci{cn matched}{MND_matched}{black}
            \cnplotwithci{cn u0}{MND_u0}{black!80}
            \cnplotwithci{cn u24}{MND_u24}{black!40}
            \cnplotwithci{cn u12}{MND_u12}{black!60}
        \end{axis}
        \end{tikzpicture}
        \vspace{-3pt}
        \caption{\normalsize$\MC{D}^\TAG{MN\rightarrow D}$}
        \label{subfig:crossnoisekavgb}
    \end{subfigure}

    \vspace{-1pt}
    {\footnotesize
    \begin{tikzpicture}
    \node [draw, fill=white, inner sep=1pt] {
        Shot SNRs:\;
        \cnlegendentry{cn matched}\,{\sf Matched}\;\;
        \cnlegendentry{cn u0}\,$\MC{U}(0,6)$\;\;
        \cnlegendentry{cn u12}\,$\MC{U}(12,6)$\;\;
        \cnlegendentry{cn u24}\,$\MC{U}(24,6)$
    };
    \end{tikzpicture}}
    \vspace{-4pt}
    \caption{Cross-noise AUSNRC (\%) of \texttt{MTP+L} \cite{Heggan2023} on $\MC{D}^\TAG{e,dev}$, averaged over $K\in\settf[5][1,2]$, for {\sf Matched}, $\MC{U}(0,6)$, $\MC{U}(12,6)$, and $\MC{U}(24,6)$ SNR sampling strategies \mixsymb, over repetition factor $R$ \ \repsymb. Shaded 95\% confidence intervals are mostly covered by plot lines. \label{fig:crossnoisekavg}}
\end{figure}
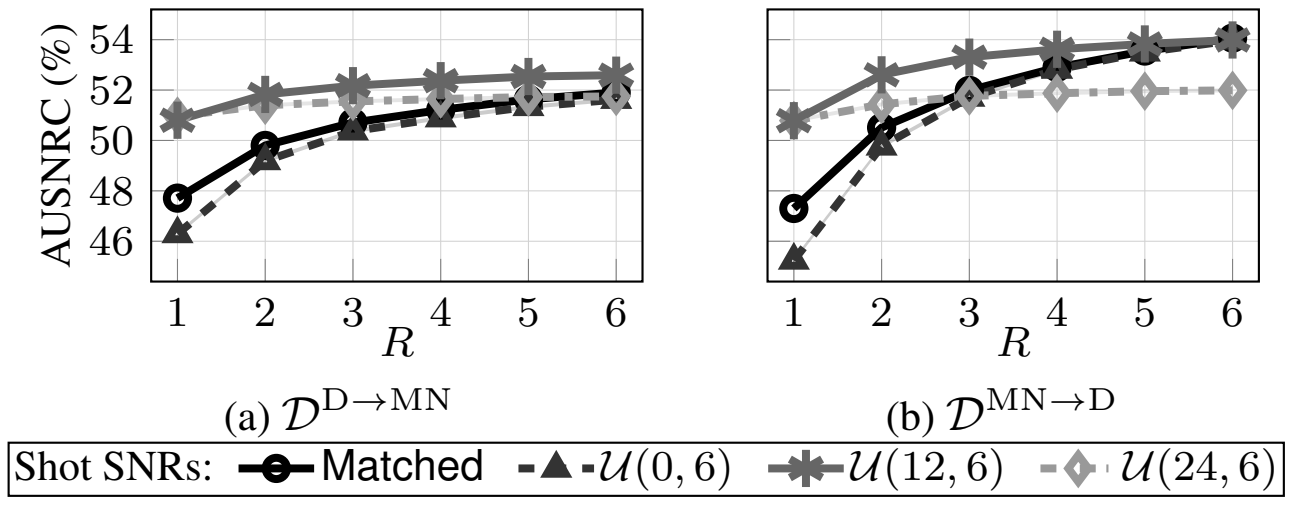

Figure \ref{fig:noisemixing} illustrates the noise mixing procedure employed in this work, both for shots and for queries. For an input audio file $x(\nu)$, a noise file $d'''(\nu)$ is drawn from the mixing noise files $\MC{D}^\TAG{mix}_t$. The noise file $d'''(\nu)$ is brought to the same length as the audio file $x(\nu)$ by padding it in a circular fashion, if it is shorter, or by randomly selecting a section of the required length, resulting in $d''(\nu)$. Both, $x(\nu)$ and $d''(\nu)$, are leveled to $-26$dBov according to ITU-T Recommendation P.56 \cite{ITU-P56} with the ``RMS'' option active. Separately, using the specified mixing SNR (dB), a mixing gain is calculated as
\begin{equation}
    g = 10^{-\text{SNR}/20\text{dB}}\text{,} \label{eq:mixgain}
\end{equation}
providing the leveled noise $\tilde{d}(\nu)=g\cdot d'(\nu)$. The mixed (noisy) audio is obtained as $y(\nu)=\tilde{x}(\nu)+\tilde{d}(\nu)$.

In our experiments, the queries in task $t$'s query set $\MC{D}_t^\TAG{Q}$ are mixed using the query noise files $\MC{D}^\TAG{DQ}_t$ as the mixing noise files $\MC{D}^\TAG{mix}_t=\MC{D}^\TAG{DQ}_t$, and the query $\textit{SNR}\in \MC{M}$ as the mixing SNR. For mixing noise to task $t$'s shot repetitions $x_{n,k,r}(\nu)$, the support noise files $\MC{D}^\TAG{DS}_t$ are used as the mixing noise files $\MC{D}^\TAG{mix}_t=\MC{D}^\TAG{DS}_t$ and the mixing SNRs are obtained from the SNR sampling strategy as either $\infty$ ({\sf Clean}), the query SNR ({\sf Matched}), or a dynamically sampled value from a probability density function (cf. Section \ref{subsec:snrsamplingstrat}).

\subsection{Encoder Models}
In this work, we utilize three different models, spanning two topologies and two pre-training datasets.
The parallel variant of \texttt{MT-SLVR} \cite{Heggan2023}, referred to as \texttt{MTP}, is currently the SOTA encoder on the (clean) MetaAudio benchmark \cite{Heggan2023, Heggan2024, Heggan2024a}. It is based on the \texttt{ResNet18} \cite{He2016} topology and outputs a $1,\!000$-dimensional vector for each audio input. The encoder pre-training was performed using the balanced training split of AudioSet \cite{Gemmeke2017}.
We further consider the model topology \texttt{HuBERT-Base} \cite{Hsu2021} with $768$-dimensional output vectors, also pre-trained on AudioSet \cite{Gemmeke2017}, called \texttt{HBA} \cite{Quatra2024}, or pre-trained on LibriSpeech-960h \cite{Panayotov2015}, called \texttt{HBS} \cite{Hsu2021}.

\section{Results and Discussion}

Table \ref{tab:mixresults} shows the area-under-SNR curve (AUSNRC) (\ref{eq:ausnrc}), averaged over $K\in\settf[5][1,2]$, of various systems, using different SNR sampling strategies but no shot repetition ($R\!=\!1$).
Note that $\MC{U}(0,\!6)$, $\MC{U}(12,\!6)$, and $\MC{U}(24,\!6)$ are close but not identical to the strategies of \cite{Chen2025} and \cite{Wang2021a} in our notation. We do not claim a direct re-implementation of those works.
As \texttt{MTP} \cite{Heggan2023} is the best investigated encoder model on the signal dataset $\MC{D}^\TAG{e, dev}$ with noise $\MC{D}^\TAG{D}$, and with \texttt{+L} being MetaAudio's \cite{Heggan2022} standard classifier, with the difference in performance between \texttt{MTP+L} \cite{Heggan2023} and \texttt{MTP+P} \cite{Heggan2023} not statistically significant, all further experiments were performed with the \texttt{MTP+L} \cite{Heggan2023} system.
We observe---expectedly---that the {\sf Matched} strategy performs better than {\sf Clean}, except for cross-noise experiments where the differing noise domains prove harmful, and is outperformed by 8 of 12 investigated SNR sampling strategies, on average rank.
On average rank, uniform distributions $\MC{U}(\cdot,\cdot)$ outperform similar normal distributions $\MC{N}(\cdot,\cdot)$, e.g., for $(12,\!6)$, $3.0\!\rightarrow\!1.4$, for $(12,\!12)$, $7.4\!\rightarrow\!4.3$, and for $(24,\!6)$, $4.4\!\rightarrow\!3.7$, probably due to the non-zero chance of drawing low SNR values. We also see a strong advantage for distributions centered at 12 or 24 dB, with a preference for narrower distributions, e.g., the ranking of average ranks of uniform distributions follows $(12,\!6)\!<\!(24,\!6)\!<\!(12,\!12)\!<\!(24,\!12)$, and for normal distributions $(12,\!6)\!<\!(24,\!6)\!<\!(24,\!12)\!<\!(12,\!12)$.
Having shots mixed with too low SNRs does not leave enough useful signal for the classifier, while too high SNRs do not prepare the system enough for distortions in the queries.
Almost everywhere, \textit{regardless of signal dataset, encoder topology, pre-training data, and classifier type, $\MC{U}(12,\!6)$ is dominant}. In cross-noise experiments, $\MC{U}(24,\!6)$ performs best, but not statistically significantly better than $\MC{U}(12,\!6)$.

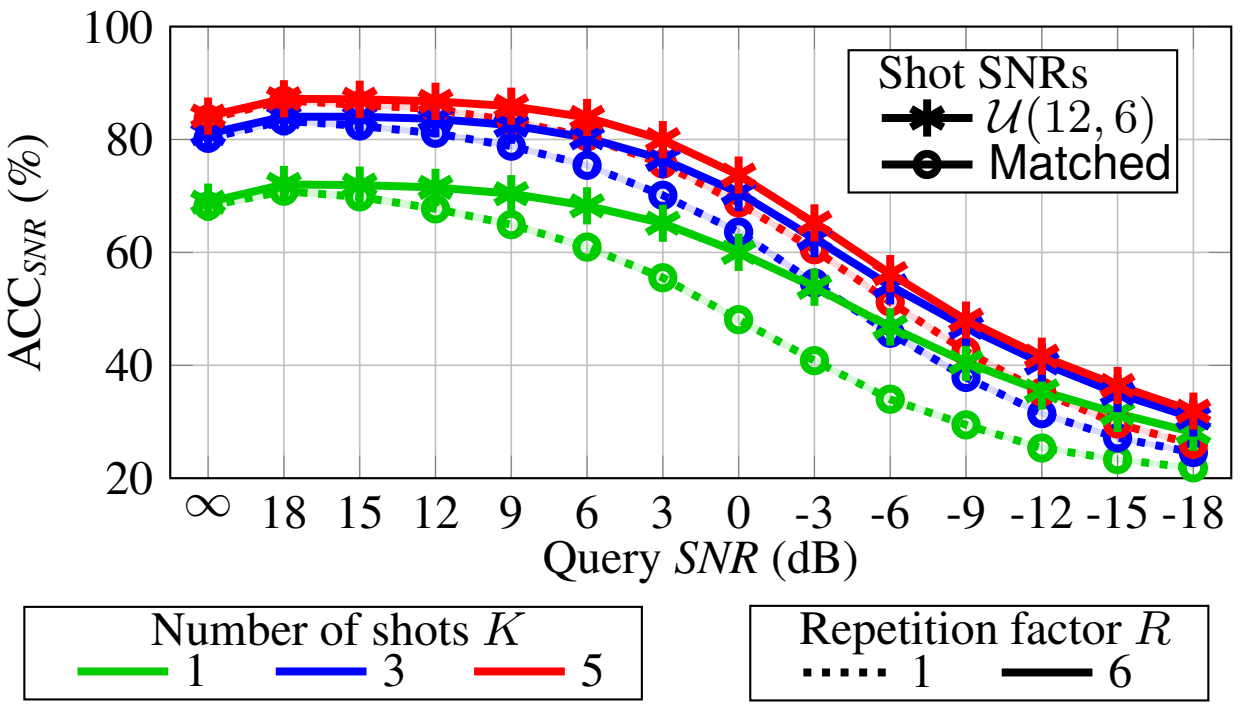
\begin{figure}[t!]
    \centering
    \begin{subfigure}[b]{1\linewidth}
        \centering
        \begin{tikzpicture}
        \begin{axis}[
            xlabel={Query $\textit{SNR}$ (dB)},
            xtick={1,...,14},
            xticklabels={$\infty$, 18, 15, 12, 9, 6, 3, 0, -3, -6, -9, -12, -15, -18},
            ytick={0.2,0.4,0.6,0.8,1.0},
            yticklabels={20,40,60,80,100},
            xmin = 0.5,
            xmax = 14.5,
            ymin = 0.2,
            ymax = 1.0,
            width=1\textwidth,
            height=130pt,
            ylabel={ACC$_{\textit{SNR}}$ (\%)},
            xlabel style={yshift=4pt},
        ]
            \addplotstyle{matched}
            \addplotstyle{u12}
            \addplotstyle{k1}
            \addplotstyle{k3}
            \addplotstyle{k5}
            \addplotstyle{r1}
            \addplotstyle{r6}

            \addplotwithci{matched_k1}{green!80!black}{matched, k1, r1}
            \addplotwithci{matched_k3}{blue}{matched, k3, r1}
            \addplotwithci{matched_k5}{red}{matched, k5, r1}
            \addplotwithci{u12_k1}{green!80!black}{u12, k1, r6}
            \addplotwithci{u12_k3}{blue}{u12, k3, r6}
            \addplotwithci{u12_k5}{red}{u12, k5, r6}

            \node [draw, fill=white, anchor=north east, inner sep=1pt] at (rel axis cs: 0.95,0.95) {
                \renewcommand{\arraystretch}{0.5}
                \setlength{\tabcolsep}{0pt}
                \begin{tabular}{l}
                    Shot SNRs\\
                    \ref{pl:u12} $\MC{U}(12,6)$\\
                    \ref{pl:matched} {\sf Matched}
                \end{tabular}
            };
        \end{axis}
        \end{tikzpicture}
    \end{subfigure}

    \begin{subfigure}[b]{1\linewidth}
        \vspace{0pt}
        \centering
        \begin{tikzpicture}
        \node [shape=rectangle, draw, inner sep=1pt] (first) {
            \renewcommand{\arraystretch}{0.5}
            \begin{tabular}{l l l}
                \multicolumn{3}{c}{{Number of shots $K$}} \\
                \ref{pl:k1} 1 & \ref{pl:k3} 3 & \ref{pl:k5} 5
            \end{tabular}
        };
        \node [shape=rectangle, draw, inner sep=1pt, right=20pt of first] {
            \renewcommand{\arraystretch}{0.5}
            \begin{tabular}{l l l}
                \multicolumn{3}{c}{{Repetition factor $R$}} \\
                \ref{pl:r1} 1 & \ref{pl:r6} 6 \\
            \end{tabular}
        };
        \end{tikzpicture}
    \end{subfigure}
    \par
    \caption{$ACC_{SNR}$ (\%) performance and shaded 95\% confidence intervals, mostly covered by the plot lines, of \texttt{MTP+L} on $\MC{D}^\TAG{e, test}$ for 5-way K-shot classification tasks when using {\sf Matched} and $\MC{U}(12,6)$ \textbf{SNR sampling strategies} \mixsymbbold\ with \textbf{repetition factors} \repsymbbold\ $R=1$ and $R=6$, respectively, and a varying number of shots $K$. Chance level is at ACC$_\textit{SNR}=20\%$, since there are $N=5$ classes per task.}
    \label{fig:kprimecurves}
\end{figure}

In the data for the cross-noise columns in Table \ref{tab:mixresults}, before averaging over $K$, we noticed that the performance difference between $\MC{U}(24,6)$ and $\MC{U}(12,6)$ diminishes with greater $K$. Presumably, having more diverse noisy examples, even if the noise is different to the test noise, helps the classifier to learn more about the actual signal. This motivates us to effectively increase the number of shots by setting $R>1$\ \repsymb, in a separate ablation.

Figure \ref{fig:crossnoisekavg} shows cross-noise AUSNRC (\ref{eq:ausnrc}) for (\subref{subfig:crossnoisekavga}) $\MC{D}^\TAG{D\rightarrow MN}$ and (\subref{subfig:crossnoisekavgb}) $\MC{D}^\TAG{MN\rightarrow D}$, averaged over $K\in\settf[5][1,2]$, for the {\sf Matched}, $\MC{U}(0,\!6)$, $\MC{U}(12,\!6)$, and $\MC{U}(24,\!6)$ SNR sampling strategies, using the \texttt{MTP+L} \cite{Heggan2023} system on $\MC{D}^\TAG{e, dev}$.
For $R=1$, we see the values as given in Table \ref{tab:mixresults}. For $R>1$, {\sf Matched}, $\MC{U}(0,\!6)$, and $\MC{U}(12,\!6)$ gain significantly, with $\MC{U}(24,\!6)$ falling behind.
Even when considering all SNR sampling strategies from Table \ref{tab:mixresults}, for $R\!>\!1$, $\MC{U}(12,\!6)$ is never outperformed by another method with a statistically significant lead, though {\sf Matched} and $\MC{U}(0,\!6)$ almost manage to do so for high $R$ and $\MC{D}^\TAG{MN\rightarrow D}$ noise, tying in with the intuition that the more noise variance there is, the more severely it may be mixed into the shots.

Figure \ref{fig:kprimecurves} shows the ACC$_{\textit{SNR}}$ (\%) (\ref{eq:benchmarkmetric}) of \texttt{MTP+L} \cite{Heggan2023} plotted over query $\textit{SNR}\in\MC{M}$, plus additionally $\textit{SNR}\rightarrow\infty$. After choosing the SNR sampling strategy on $\MC{D}^\TAG{e, dev}$, the signal dataset here is $\MC{D}^\TAG{e, test}$, and noise is $\MC{D}^\TAG{D}$. We compare our best SNR sampling strategy $\MC{U}(12,6)$ from Table \ref{tab:mixresults}, using $R\!=\!6$, with privileged {\sf Matched}, using $R\!=\!1$, thus showing the effects of both of our methods. For all displayed $K$, our proposed $\MC{U}(12,6)$ method with the proposed shot repetition excels in all query SNR conditions.

Table \ref{tab:repetitionresults} shows a more extensive overview of the $\MC{U}(12,\!6)$ SNR sampling strategy by reporting AUSNRC (\%) (\ref{eq:ausnrc}) under the same setup as in Figure \ref{fig:kprimecurves} for an extended set of configurations of $K$ and $R$. Whenever $K$ is increased (costly additional shots) or the number $R$ of cheap repetitions is increased, performance tends to improve.
The system without repetition ($R\!=\!1)$ with \colorbox{yellow!80}{$K\!=\!3$}, \colorbox{gray!40}{$K\!=\!4$}, \colorbox{violet!30}{$K\!=\!5$} is matched or outperformed by the correspondingly colored ranges \colorbox{yellow!80}{$K\!=\!2$ and $R\!\geq\!4$}, \colorbox{gray!40}{$K\!=\!3$ and $R\!\geq\!3$}, \colorbox{violet!30}{$K\!=\!4$ and $R\!\geq\!2$}, \textit{indicating shot repetition to be effective.}

\begin{table}[t!]
    \centering
    \caption{AUSNRC (\%) with 95\% confidence intervals of \texttt{MTP+L} \cite{Heggan2023} on $\MC{D}^\TAG{e, test}$ for 5-way K-shot classification tasks using our $\MC{U}(12,\!6)$ \textbf{SNR sampling strategy} \mixsymbbold\ from Table \ref{tab:mixresults} with shot repetition $R\in\settf[6][1,2]$. Best per column is \textbf{bold}, second best \underline{underlined}.}
    \label{tab:repetitionresults}
    \setlength{\tabcolsep}{3.4pt}
    \renewcommand{\arraystretch}{0.6}
    \footnotesize
    \begin{tabular}{c|r|rrrrr}
        \toprule
        & $R$ & \textcolor{green!80!black}{$K=1$} & $K=2$ & \textcolor{blue}{$K=3$} & $K=4$ & \textcolor{red}{$K=5$} \\
        \midrule
        \hspace{-3pt}\multirow{6}{*}[6pt]{\rotatebox[origin=c]{90}{\begin{tabular}{c}
            SNR Sampling\\
            Strategy (ours):\\
            $\MC{U}(12,6)$%
        \end{tabular}}}\hspace{-5pt}
         & $1$ & \hspace{-2pt}$51.63^{\pm 0.19}$\hspace{-3pt} & \ \hspace{-6pt}$57.65^{\pm 0.18}$\hspace{-3pt} & \ \cellcolor{yellow!80}\ \ \hspace{-8pt}$60.99^{\pm 0.17}$\hspace{-3pt} & \ \cellcolor{gray!40}\ \ \hspace{-8pt}$62.98^{\pm 0.17}$\hspace{-3pt} & \ \cellcolor{violet!30}\ \hspace{-6pt}$64.38^{\pm 0.16}$\hspace{-3pt} \\
         & $2$ & \hspace{-2pt}$53.57^{\pm 0.18}$\hspace{-3pt} & \ \hspace{-6pt}$59.92^{\pm 0.17}$\hspace{-3pt} & \ \ \hspace{-8pt}$62.91^{\pm 0.17}$\hspace{-3pt} & \ \ \cellcolor{violet!30}\ \hspace{-8pt}$64.41^{\pm 0.16}$\hspace{-3pt} & \ \hspace{-6pt}$65.76^{\pm 0.16}$\hspace{-3pt} \\
         & $3$ & \hspace{-2pt}$54.32^{\pm 0.18}$\hspace{-3pt} & \ \hspace{-6pt}$60.86^{\pm 0.17}$\hspace{-3pt} & \ \ \cellcolor{gray!40}\ \hspace{-8pt}$63.49^{\pm 0.17}$\hspace{-3pt} & \ \ \cellcolor{violet!30}\ \hspace{-8pt}$64.84^{\pm 0.16}$\hspace{-3pt} & \ \hspace{-6pt}$65.94^{\pm 0.16}$\hspace{-3pt} \\
         & $4$ & \hspace{-2pt}$54.73^{\pm 0.18}$\hspace{-3pt} & \ \cellcolor{yellow!80}\ \hspace{-6pt}$60.99^{\pm 0.18}$\hspace{-3pt} & \ \ \cellcolor{gray!40}\ \hspace{-8pt}$\underline{63.70}^{\pm 0.16}$\hspace{-3pt} & \ \ \cellcolor{violet!30}\ \hspace{-8pt}$65.10^{\pm 0.16}$\hspace{-3pt} & \ \hspace{-6pt}$66.13^{\pm 0.16}$\hspace{-3pt} \\
         & $5$ & \hspace{-2pt}$\underline{54.84}^{\pm 0.18}$\hspace{-3pt} & \ \cellcolor{yellow!80}\ \hspace{-6pt}$\underline{61.24}^{\pm 0.17}$\hspace{-3pt} & \ \ \cellcolor{gray!40}\ \hspace{-8pt}$\pmb{63.93}^{\pm 0.17}$\hspace{-3pt} & \ \ \cellcolor{violet!30}\ \hspace{-8pt}$\underline{65.50}^{\pm 0.16}$\hspace{-3pt} & \ \hspace{-6pt}$\pmb{66.56}^{\pm 0.16}$\hspace{-3pt} \\
         & $6$ & \hspace{-2pt}$\pmb{55.04}^{\pm 0.18}$\hspace{-3pt} & \ \cellcolor{yellow!80}\ \hspace{-6pt}$\pmb{61.49}^{\pm 0.17}$\hspace{-3pt} & \ \ \cellcolor{gray!40}\ \hspace{-8pt}$\pmb{63.93}^{\pm 0.17}$\hspace{-3pt} & \ \ \cellcolor{violet!30}\ \hspace{-8pt}$\pmb{65.68}^{\pm 0.16}$\hspace{-3pt} & \ \hspace{-6pt}$\underline{66.46}^{\pm 0.16}$\hspace{-3pt} \\
        \bottomrule
    \end{tabular}
\end{table}

\section{Limitations}
Shot repetition multiplies the number of encoder inferences for enrollment by R. We do not compare against generic augmentations or denoising methods. These remain to be studied.

\section{Conclusions}

In this paper, we propose two support set augmentation methods, SNR sampling and shot repetition, both designed to achieve superior noise robustness. In our extensive experiments, we propose a strong SNR sampling strategy that excels for the considered classification systems, signal datasets, and even for mismatched noise domains between shots and queries, when combined with shot repetition. Further, we have shown that using shot repetition consistently increases performance, regardless of the number of shots $K$. Most importantly, our results indicate that for $K\!\geq\!2$, shot repetition can give gains comparable to adding more shots, without incurring the additional data collection costs typically associated with increasing $K$.

\clearpage
\ninept
\section{Acknowledgments}
J. M. von Aspern is funded by iTUBS mbH, Braunschweig, which received funds from NXP Semiconductors N.V., Belgium.

\section{Compliance with Ethical Standards}
This research study was conducted retrospectively using human and animal subject data made available in open access. Ethical approval was not required.

\end{document}